\documentclass{iopjournal}
\usepackage{amsmath}

\begin{document}

\articletype{Paper} 

\title{Emerging $\gamma$-soft-like spectrum in  $^{196}$Pt in the SU3-IBM (II)}

\author{Chunxiao Zhou$^{1,2,*}$\orcid{0000-0003-2794-5955}, Xue Shang$^{1,2,*}$, Bingcheng He$^{3,*}$, Dongkang Li$^{4,*}$, Tao Wang$^{4,*}$\orcid{0000-0002-9013-0399} and Lorenzo Fortunato$^{5,6,*}$\orcid{0000-0003-2137-635X}}

\affil{$^1$ College of Mathematics and Physics Science, Hunan University of Arts and Science, Changde 415000,  China}

\affil{$^2$ Hunan Province Key Laboratory of Optoelectronic Information Integration and Optical Manufacturing Technology, Changde, 415000, China}

\affil{$^3$ Department of Physics and Astronomy, University of Tennessee, Knoxville, TN 37996, USA}

\affil{$^4$  College of Physics and Engineering Technology, Tonghua Normal University, Tonghua 134000,  China}

\affil{$^5$   Dipartimento di Fisica e Astronomia ``G.Galilei''-Universit$\grave{a}$ di Padova, via Marzolo 8, I-35131 Padova, Italy}

\affil{$^6$  INFN-Sez.di Padova, via Marzolo 8, I-35131 Padova, Italy}

\affil{$^*$Author to whom any correspondence should be addressed.}

\email{zhouchunxiao567@163.com, 1479266576@qq.com,  bhe@anl.gov, ldk667788@163.com, suiyueqiaoqiao@163.com and fortunat@pd.infn.it}


\begin{abstract}
$^{196}$Pt is investigated using an extended interacting boson model Hamiltonian that incorporates the SU(3) mapping terms of the rigid triaxial rotor. This extension aims to address two discrepancies identified in our previous investigation: the overestimated $B(E2;2_{2}^{+}\rightarrow 0_{1}^{+})$ value and the positive value of quadrupole moment $Q(6_{1}^{+})$. The calculations show that $B(E2;2_2^+\rightarrow0_1^+)$ can be strongly suppressed through destructive interference, but this suppression is accompanied by an unsatisfactory description of the spectroscopic quadrupole moments. Relaxing the strict suppression condition on the B(E2) transition improves the overall description of the low-lying states and the quadrupole moments. Comparison with the geometric triaxial-rotor model suggests that further refinements should focus on modifying the effective triaxiality while preserving the destructive interference mechanism.
\end{abstract}

\section{Introduction}

Atomic nuclei exhibit a rich variety of collective excitations, among which triaxial deformation has attracted renewed interest in recent years. The rigid triaxial rotor model, introduced by Davydov and Filippov \cite{Davydov1958}, provides one of the simplest descriptions of nuclear collectivity with non-axial symmetry, and was extensively developed and applied to nuclei following its inception \cite{Gupta1989, Esser1997}. Recently, mounting evidence has indicated that triaxiality plays a more important role than previously recognized. Otsuka \textit{et al.} pointed out that some traditionally axially symmetric nuclei, such as $^{166}$Er and $^{154}$Sm \cite{otsuka2019, tsunoda2021, Otsuka2025}, exhibit ``small triaxiality'', which has been experimentally verified \cite{Kleeman25,Abdulhamid2024}. These findings suggest that triaxiality may be a common feature of heavy deformed nuclei rather than a rare occurrence limited to a few special cases \cite{Otsuka2025}.

While the rotor model offers a direct geometric picture of triaxial collectivity, a powerful algebraic framework for describing nuclear collective motion is provided by the interacting boson model (IBM) \cite{arima1975, arima1976, arima1978}. In its simplest version, known as IBM-1, nucleon pairs are treated as $s$ ($L=0$) or $d$ ($L=2$) boson, and the Hamiltonian contains up to two-body interactions. This model gives rise to four dynamical symmetry limits corresponding to different nuclear shapes: spherical (the U(5) symmetry limit), prolate (the SU(3) symmetry limit), oblate (the $\mathrm{\overline{SU(3)}}$ symmetry limit) and $\gamma$-soft (the O(6) symmetry limit) shapes. Rigid triaxial shape, however, requires to go beyond two-body interactions and incorporate higher-order interactions \cite{Heyde1984,smirnov2000,zhang2014}. 

Recently, an SU(3)-symmetry-based extension of the interacting boson model, denoted as SU3-IBM, has been proposed. The constructed Hamiltonian combines the U(5) and SU(3) symmetry limits, plus the SU(3) higher-order interactions, enabling the model to describe the prolate, oblate, various $\gamma$-soft and various triaxial deformations together. The SU3-IBM has been applied to a variety of investigations, including the explanation of the B(E2) anomalies \cite{Wang20,Zhang22,Wang23,Zhang24,Pan24,Teng25,Zhang25,Teng251,Cheng25,Teng252,Teng253,Zhang26,Wang26,Teng26}, the newly proposed spherical-like $\gamma$-soft spectra to resolve the spherical nucleus puzzle \cite{Wang22,Wang251,Wang252,Zhao26}, the prolate-oblate asymmetric shape transitions in the Hf-Hg region \cite{Fortunato11,Zhang12,Wang231,TengXe}, and the E(5)-like spectra in $^{82}$Kr \cite{zhou2023}. Most recently, it has been extended to describe the small rigid triaxiality in well-deformed nuclei such as $^{154}$Sm \cite{zhou2026} and $^{166}$Er \cite{zhou_2026}.
 
One particularly interesting aspect of the SU3-IBM is the emergence of a novel O(6)-like $\gamma$-softness rooted in the SU(3) symmetry, which differs from the conventional $\gamma$-softness in the O(6) symmetry limit. The $\gamma$-soft nucleus $^{196}$Pt has long served as a representative example of the $\gamma$ softness. It therefore provides a suitable case for exploring this type of the new $\gamma$-softness. Within this framework, we have investigated the low-lying structure of $^{196}$Pt \cite{Wang24}. Specifically, we found that the new O(6)-like $\gamma$-softness emerged near the middle point of the transition region from the U(5) symmetry limit to the SU(3) degenerate point, with the fourth-order interaction ($C_{2}^{2}[\mathrm{SU(3)}]$) serving only as minor supplementary term. Thus, this $\gamma$-softness can be regarded as arising from the competition between the prolate and oblate deformationss. In the subsequent study \cite{zhou2027}, by contrast, the fourth-order interaction acts as an essential ingredient. In this scenario, the $\gamma$-softness is built upon the rigid triaxiality, yielding better fits to the experimental data for both energy levels and quadrupole moments. Nevertheless, one notable discrepancy persists in the calculations: the calculated $B(E2;2_{2}^{+}\rightarrow 0_{1}^{+})$ value is significantly larger than the near-zero experimental value. 

It is worth noting that Wood \textit{et al.} demonstrated the E2 properties of the $2_{1}^{+}$ and $2_{2}^{+}$ states in $^{196}$Pt within a triaxial rotor model \cite{wood2004,allmond2010}. The vanishing $B(E2;2_{2}^{+}\rightarrow 0_{1}^{+})$ was explained by a destructive interference effect between the triaxiality angle and the mixing angle. To incorporate this triaxial rotor physics into the IBM, a mapping from the geometric rotor into the algebraic framework is required. In the SU(3) symmetry limit,  Smirnov \textit{et al.} demonstrated that a triaxial rotor can be realized by including the SU(3) higher-order interactions \cite{smirnov2000}. Subsequently, Zhang \textit{et al.} derived a systematic mapping of the triaxial rotor Hamiltonian into these boson terms in finite-$N$ systems \cite{zhang2014}, providing the algebraic foundation for introducing geometric triaxiality into the IBM. Inspired by these developments, in this work we extend the Hamiltonian by incorporating the SU(3) mapping terms of the rigid triaxial-rotor, aiming to introduce the interference effect to address the aforementioned discrepancy.

The paper is organized as follows. In Section 2, we introduce the Hamiltonian employed in this work. Section 3 examines the evolution of the $B(E2)$ values and quadrupole moments. In Section 4, we present the calculated energy levels, $B(E2)$ transition rates, and quadrupole moments, and compare them with experimental data and previous results. Sections 5 and 6 present the discussion and conclusions, respectively.

\section{The Hamiltonian}

The Hamiltonian used in this work includes the SU(3) mapping terms of the rigid triaxial rotor. This section first reviews the essential elements of this mapping and then presents the specific IBM Hamiltonian used in the present calculations. 
\subsection{SU(3) realization of the triaxial rotor Hamiltonian}
The Hamiltonian of the rigid triaxial rotor model is 

\begin{equation} H_{\mathrm{rot}}=A_{1}L_{1}^{2}+A_{2}L_{2}^{2}+A_{3}L_{3}^{2},
\label{eq1}
\end{equation}
where parameters $A_{1}$, $A_{2}$, $A_{3}$ are related to the components of the inertia tensor $J_{1}$, $J_{2}$, $J_{3}$ by $A_{k}=1/(2J_{k})~(k=1,2,3)$, with $J_{1}\geq J_{2}\geq J_{3}$. The operators $L_{k}$ represent the components of the total collective angular momentum in the body-fixed frame. According to the analysis given in \cite{leschber1987}, Eq. (\ref{eq1}) can be rewritten as 
\begin{equation}
H_{\mathrm{rot}}=aL^{2}+bX_{3}^{c}+cX_{4}^{c}, 
  \label{eq2}
\end{equation}
where
\begin{equation}
L^{2}=L_{1}^{2}+L_{2}^{2}+L_{3}^{2},
\label{eq3}
\end{equation}
\begin{equation}
X_{3}^{c}=\sum_{\alpha\beta}L_{\alpha}Q_{\alpha\beta}^{c}L_{\beta}=\lambda_{1}L_{1}^{2}+\lambda_{2}L_{2}^{2}+\lambda_{3}L_{3}^{2}, 
\label{eq4}
\end{equation}
\begin{equation}
X_{4}^{c}=\sum_{\alpha\beta\gamma}L_{\alpha}Q_{\alpha\beta}^{c}Q_{\beta\gamma}^{c}L_{\gamma}=\lambda_{1}^{2}L_{1}^{2}+\lambda_{2}^{2}L_{2}^{2}+\lambda_{3}^{2}L_{3}^{2}. 
\label{eq5}
\end{equation} 
Here $L_{\alpha(\beta, \gamma)}$ and $Q_{\alpha\beta(\beta\gamma)}^{c}$ denote the Cartesian forms of the angular momentum operators and the quadrupole moment operators,respectively, which are defined by

\begin{equation}
L_{\alpha}=\int \rho(r)(x_{\beta}v_{\gamma}-x_{\gamma}v_{\beta})\mathrm{d}^{3}r,
\label{eq6}
\end{equation}

\begin{equation}
Q_{\alpha\beta}^{c}=\int \rho(r)(3x_{\alpha}x_{\beta}-r^{2}\delta_{\alpha\beta})\mathrm{d}^{3}r,
\label{eq7}
\end{equation}
where $v_{\alpha}=-i\frac{\partial }{\partial x_{\alpha}}$ and $\rho(r)$ represents the nuclear density. In the principal-axes system, the expectation values of the quadrupole moment take the diagonal form  $\langle Q_{\alpha\beta}^{c}  \rangle=\lambda_{\alpha}\delta_{\alpha\beta}$. A term-by-term
comparison of Eq. (\ref{eq2}) with Eq. (\ref{eq1}) can gives
\begin{equation}
A_{k}=a+b\lambda_{k}+c\lambda_{k}^{2}\quad(k=1,2,3),
\label{eq8}
\end{equation}
or, equivalently,
\begin{equation}
\begin{aligned}
a&=\sum_{\alpha}a_{\alpha}A_{\alpha},\quad a_{\alpha}=\lambda_{1}\lambda_{2}\lambda_{3}/D_{\alpha},\\
b&=\sum_{\alpha}b_{\alpha}A_{\alpha},\quad b_{\alpha}=\lambda_{\alpha}^{2}/D_{\alpha},\\
c&=\sum_{\alpha}c_{\alpha}A_{\alpha},\quad c_{\alpha}=\lambda_{\alpha}/D_{\alpha},
\end{aligned}
\label{eq9}
\end{equation}
with $D_{\alpha}=2\lambda_{\alpha}^{3}+\lambda_{1}\lambda_{2}\lambda_{3}$
\cite{zhang2014}. 

Using the spherical tensor formulas \cite{Teng2024, Zhang25}, the frame-independent expressions presented in Eq. (\ref{eq3})-(\ref{eq5}) can be rewritten as
\begin{equation}
L^{2}=\sqrt{5}(L\times L)^{(0)},
\label{eq10}
\end{equation}

\begin{equation}
X_{3}^{c}=\frac{\sqrt{30}}{6}(L\times Q^{c} \times L)^{(0)},
\label{eq11}
\end{equation}

\begin{equation}
X_{4}^{c}=-\frac{5\sqrt{3}}{18}[(L\times Q^{c}) \times (L \times Q^{c})]^{(0)}.
\label{eq12}
\end{equation}
These expressions provide an algebraic realization of the triaxial rotor. The SU(3) image of the rotor Hamiltonian has the same functional form as Eq (\ref{eq2}), and can be expressed as 
\begin{equation}
H_{SU(3)}=aL^{s}L^{s}+bX_{3}^{s}+cX_{4}^{s}.  
\label{eq13}
\end{equation}
The operators $X_{3}^{s}$ and $X_{4}^{s}$ are defined analogously to $X_{3}^{c}$ and $X_{4}^{c}$ in Eqs. (\ref{eq4}) and (\ref{eq5}), but with the operators $L$ and $Q^{c}$  replaced by the $L^{s}$ and $Q^{s}$ of the SU(3) shell model shown below. 
\begin{equation}
L_{u}^{s}=\sum_{i=1}^{A}(\vec{r}_{i}\times\vec{p}_{i})_{u},
\label{eq14}
\end{equation}
\begin{equation}
Q_{u}^{s}=\sqrt{\frac{4\pi}{5}}\sum_{i=1}^{A}\left[r_{i}^{2}Y_{2u}(\vec{r}_{i})+p_{i}^{2}Y_{2u}(\vec{p}_{i})\right].
\label{eq15}
\end{equation}

Since a rigid rotor Hamiltonian can be mapped exactly into the SU(3) shell model under the $\mathrm{SU(3)}\supset \mathrm{SO(3)}$ integrity basis, Zhang \textit{et al.} demonstrated that the same mapping given in Eq. (\ref{eq13}) can also be realized in the SU(3) symmetry limit of the IBM \cite{zhang2014}. Specifically, the operators $L^{s}$ and $Q^{s}$ will be replaced by $L^{b}$ and $Q^{b}$, respectively, which are defined as
\begin{equation}
L^{b}=\sqrt{10}(d^{\dag}\times \tilde{d})^{(1)},
\label{eq16}
\end{equation}
\begin{equation}
Q^{b}=2\sqrt{2}\left[(d^{\dag}\times\tilde{s}+s^{\dag}\times \tilde{d})^{(2)}-\frac{\sqrt{7}}{2}(d^{\dag}\times \tilde{d})^{(2)}\right].
\label{eq17}
\end{equation}

\subsection{Hamiltonian employed in the current study}
Considering the aforementioned mapping relation, in this paper we employ an extended IBM Hamiltonian that incorporates a $d$-boson-number term, an SU(3) Casimir contribution, and the mapped triaxial-rotor terms:
\begin{equation}
H=\alpha n_{d}+H_{S}+H_{D},
\label{eq18}
\end{equation}
where $\alpha$ is the fitting parameter, $n_{d}=d^{\dag}\cdot\tilde{d}$ is the $d$-boson number operator. 

$H_{S}$ is given by
\begin{equation}
H_{S}=-a_{1}\frac{C_{2}[\mathrm{SU(3)}]}{2N}+a_{2}\frac{C_{3}[\mathrm{SU(3)}]}{2N^{2}}+a_{3}\frac{C_{2}^{2}[\mathrm{SU(3)}]}{2N^{3}}, 
\label{eq19}
\end{equation}
where $N$ is the total boson number. The quadratic and cubic SU(3) Casimir operators are defined as
\begin{equation}
 C_{2}[SU(3)]=2 Q\cdot Q +\frac{3}{4} L \cdot L,
 \label{eq20}
\end{equation}
\begin{equation}
 C_{3}[SU(3)]=-\frac{4\sqrt{35}}{9}[ Q \times Q \times Q ]^{0}-\frac{\sqrt{15}}{2}[ L \times Q \times L ]^{0},
 \label{eq21}
 \end{equation}
where $L=\sqrt{10}[d^{\dag}\times\tilde{d}]^{1}$, $Q=[d^{\dag}\times\tilde{s}+s^{\dag}\times \tilde{d}]^{(2)}-\frac{\sqrt{7}}{2}[d^{\dag}\times \tilde{d}]^{(2)} $ are the SU(3) generators  (Note that $Q$ differs from $Q^{b}$ in
Eq. (\ref{eq17}) by a factor of $2\sqrt{2}$). Under the group chain $\text{U(6)}\supset \text{SU(3)}\supset \text{O(3)}$, the eigenvalues of the Casimir operators can be expressed in terms of the SU(3) irreps ($\lambda$, $\mu$) as
\begin{equation}
 \langle C_{2}[SU(3)]\rangle=\lambda^{2}+\mu^{2}+\lambda\mu+3\lambda+3\mu,
 \label{eq22}
\end{equation}
\begin{equation}
 \langle C_{3}[SU(3)]\rangle=\frac{1}{9}(\lambda-\mu)(2\lambda+\mu+3)(\lambda+2\mu+3).
 \label{eq23}
\end{equation}

For the SU(3) symmetry limit ($\alpha=0$), the ground-state irrep $(\lambda_0,\mu_0)$ is determined by minimizing $\langle H_S\rangle$ for a given set of parameters $a_1$, $a_2$, and $a_3$. For the selected ground-state irrep, the corresponding parameter condition can be written as \cite{zhou_2026}
\begin{equation}
a_{3}=\frac{a_{1} N^{2}}{2g(\lambda_{0},\mu_{0})}-\frac{a_{2} N}{6g(\lambda_{0},\mu_{0})}(3+\lambda_{0}+2\mu_{0} ),
\label{eq10}
\end{equation}
where $g(\lambda_{0},\mu_{0})=\lambda_{0}^{2}+\mu_{0}^{2}+3\lambda_{0}+3\mu_{0}+\lambda_{0}\mu_{0}$. In our previous study of $^{196}$Pt, the combination of $H_{S}$ with the boson-number term $n_{d}$ was found to produce the new O(6)-like $\gamma$-softness \cite{Wang24,zhou2027}.

The remaining term $H_{D}$ has the same functional form as Eq. (\ref{eq13}) and can be expressed as 
\begin{equation}
\hat{H}_{D}=t_{1}[ L \times  Q \times  L]^{(0)}+t_{2}[( L \times  Q )^{(1)} \times ( L  \times  Q )^{(1)}]^{(0)}+t_{3} L^{2}.
\label{eq24}
\end{equation}
The parameters in Eq. (\ref{eq13}) and Eq. (\ref{eq24}) are related by
\begin{equation}
t_{1}=\frac{2\sqrt{15}}{3}b,\qquad
t_{2}=-\frac{20\sqrt{3}}{9}c,\qquad
t_{3}=a.
\label{eq25}
\end{equation}
Accordingly, the primary role of $H_D$ is to introduce the triaxial rotor dynamics into the IBM, rather than higher-order corrections to rotational motion. It therefore governs the rotational excitations and contributes only to excited states, with no contribution to the ground state. Wood \textit{et al.} \cite{wood2004} have shown that the triaxial rotor model generate an interference effect between the
triaxiality angle and the mixing angle, which suppresses the
$B(E2;2_{2}^{+}\rightarrow0_{1}^{+})$ value. The SU(3) mapping terms are therefore included in the present Hamiltonian to introduce the interference effect and resolve the discrepancy identified in our previous investigation.

\section{The evolution of the B(E2) values and the quadrupole moments}

In our previous study of $^{196}$Pt \cite{zhou2027}, the Hamiltonian $n_{d}+H_{S}$ successfully reproduced the $\gamma$-soft spectrum but failed to describe several experimental observable, such as the near-zero $B(E2;2_{2}^{+}\rightarrow 0_{1}^{+})$ value and the negative $Q(6_{1}^{+})$ value. In this work, we retain the $\hat{n}_{d}+\hat{H}_{S}$ structure and supplement it with the full triaxial rotor mapping  $\hat{H}_{D}$ to explore whether the additional rotational terms can improve the description of $^{196}$Pt. Thus, all parameters associated with $n_d$ and $H_S$ are fixed at  $\alpha=362.5$~keV, $a_{1}=589.4$~keV, $a_{2}=277.0$~keV, and $a_{3}=103.1$~keV, which are identical to those used in Ref.~\cite{zhou2027}.

\begin{figure}
\includegraphics[width=0.5\columnwidth]{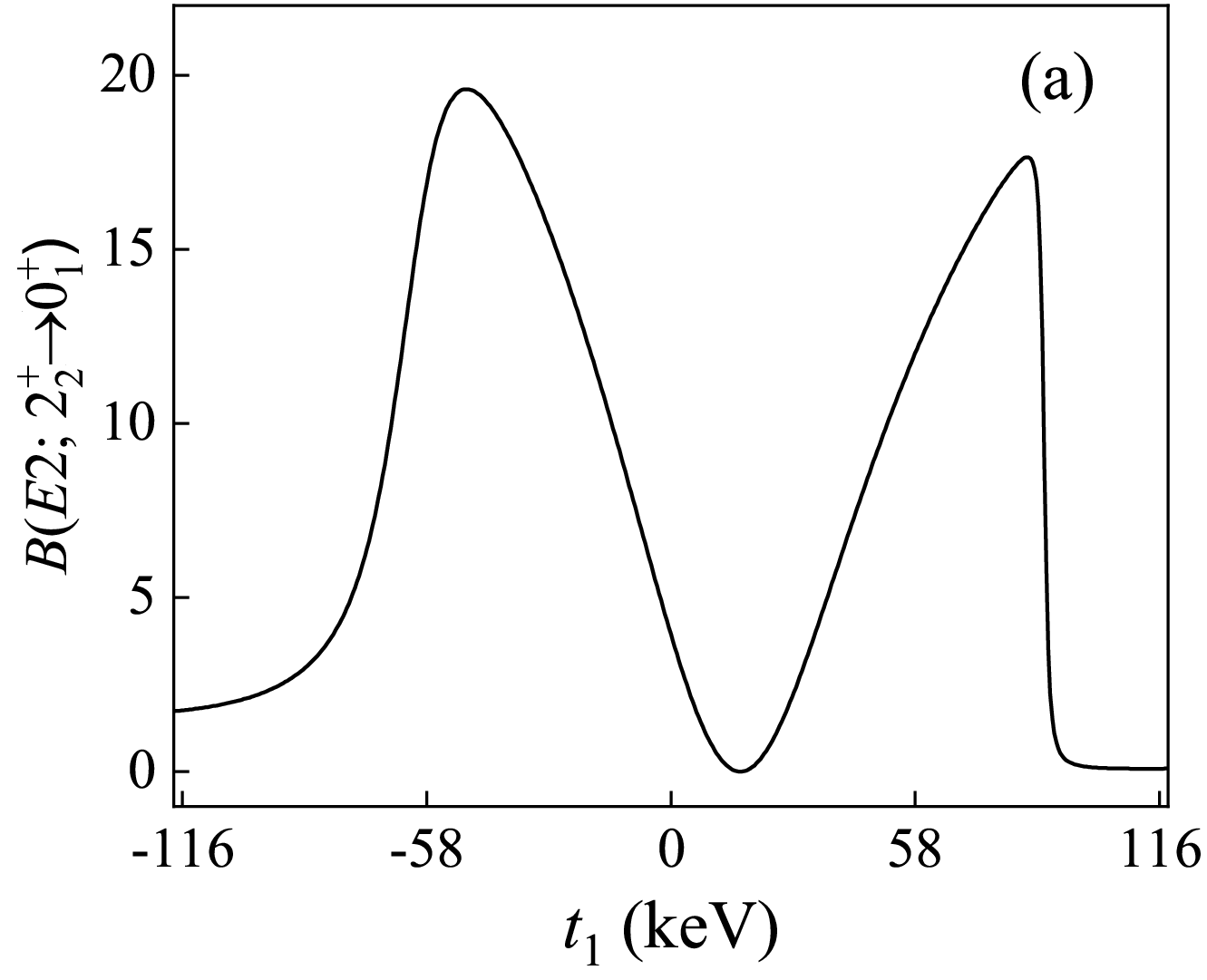}
\includegraphics[width=0.5\columnwidth]{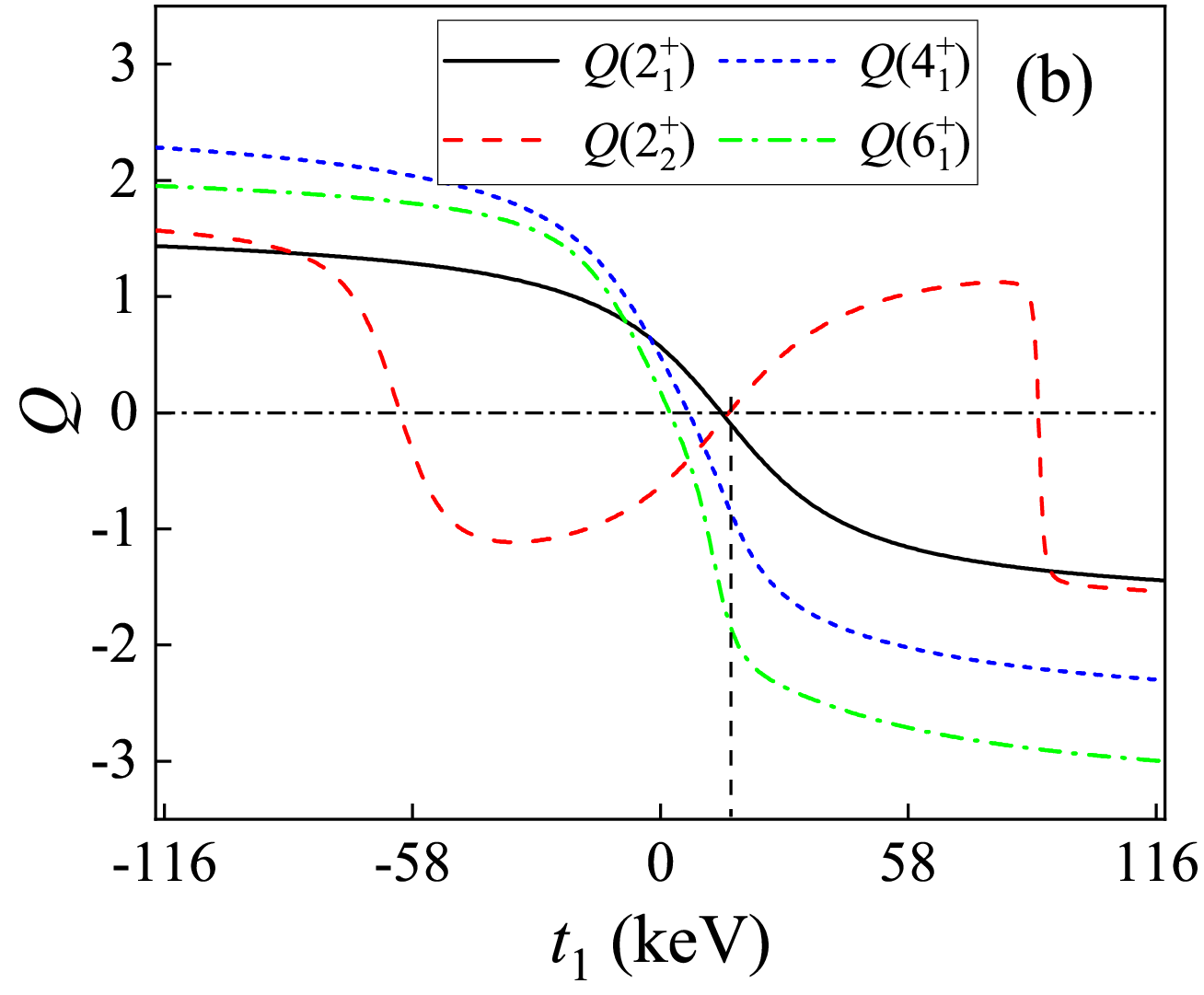}
\caption{Calculated (a) $\textrm{B(E2};2_{2}^{+}\rightarrow 0_{1}^{+})$ values (unit in W.u.), and (b) quadrupole moment (unit in eb) of the $2_{1}^{+}$, $2_{2}^{+}$, $4_{1}^{+}$, and $6_{1}^{+}$  states as functions of $t_{1}$. Other parameters are fixed at  $\alpha=362.5$keV, $a_{1}=589.4$keV, $a_{2}=277.0$keV, $a_{3}=103.1$keV, $t_{2}=0$, and $t_{3}=0$.}\label{fig1}
\end{figure}

The sensitivity of the $B(E2;2_{2}^{+}\rightarrow 0_{1}^{+})$ value and spectroscopic quadrupole moments to the newly introduced terms are examined by varying $t_1$ and $t_2$ independently. Fig. \ref{fig1}(a) shows the calculated $\textrm{B(E2};2_{2}^{+}\rightarrow 0_{1}^{+})$ as a function of $t_{1}$, with $t_{2}=t_{3}=0$. It can be seen that transition strength reaches a minimum value $5.83 \times 10^{-7}$~W.u. at $t_{1}=16.5$~keV, which is in agreement with the experimental result. However, as shown in Fig. \ref{fig1}(b), the quadrupole moments obtained at this parameter value (the values corresponding to the dashed lines) differ significantly from the experimental data, where the signs of the calculated $Q(2_{1}^{+})$, $Q(2_{2}^{+})$ and $Q(4_{1}^{+})$ are opposite to those of the corresponding experimental results.  

\begin{figure}
\includegraphics[width=0.5\columnwidth]{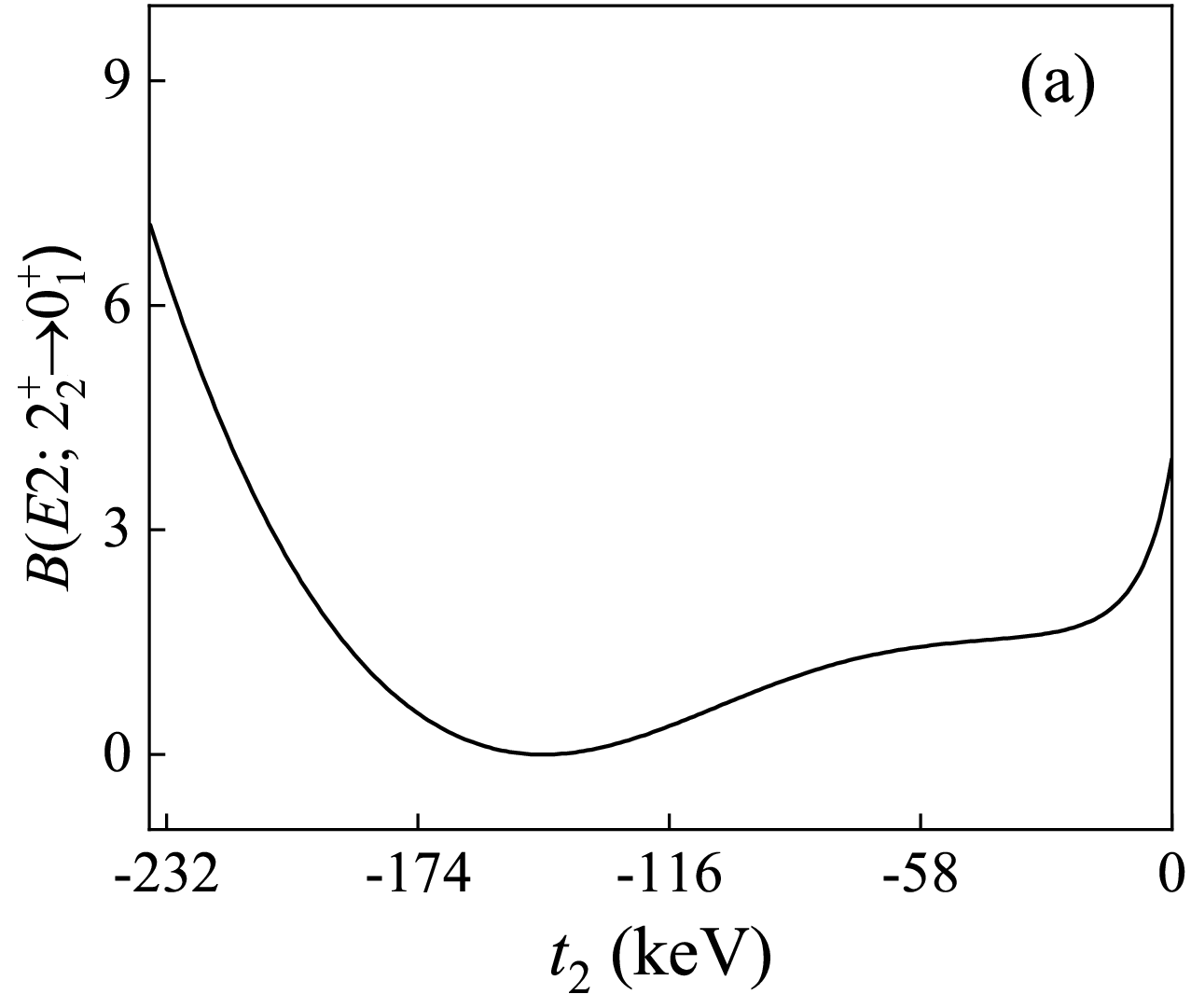}
\includegraphics[width=0.5\columnwidth]{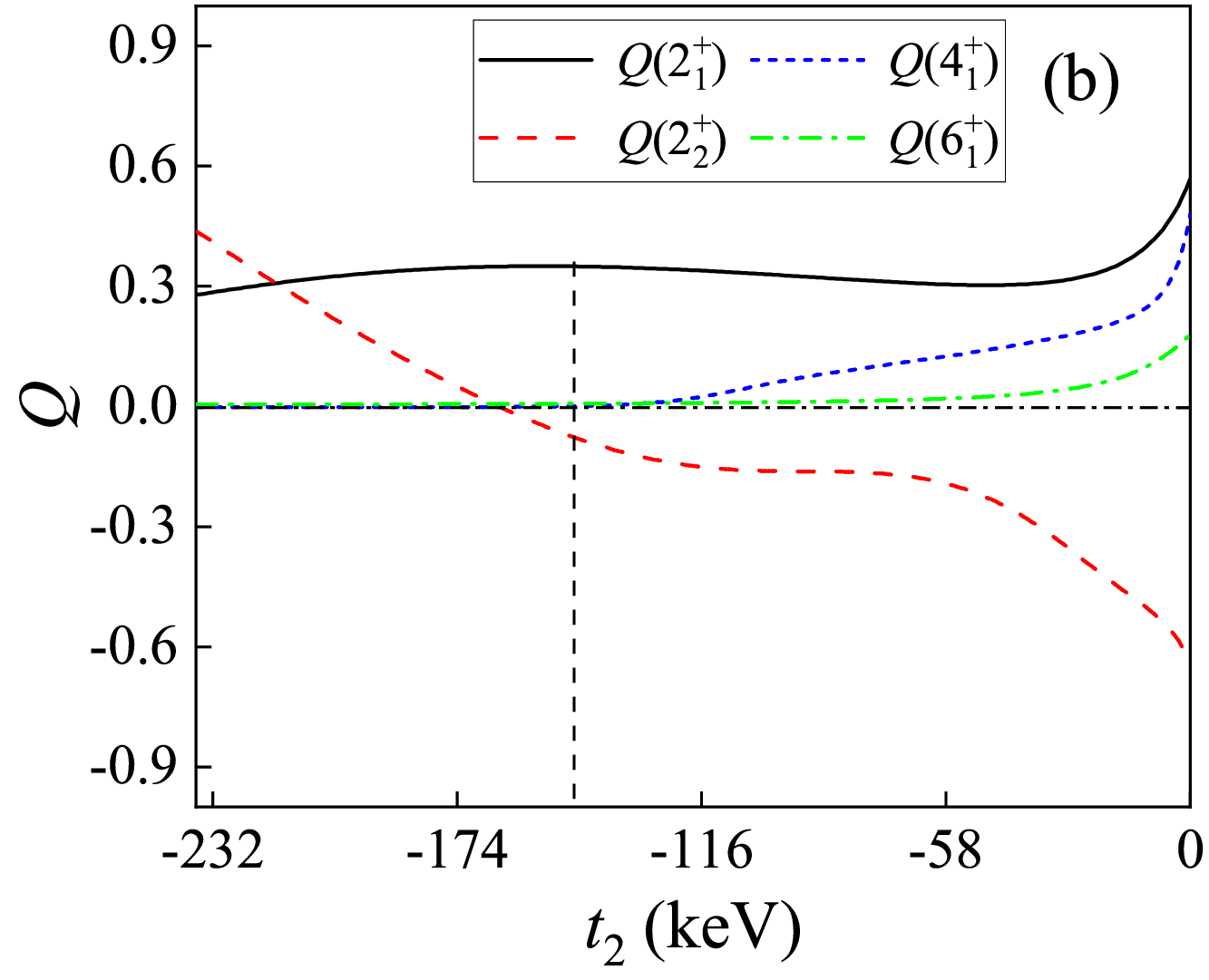}
\caption{Same as Fig.~\ref{fig1}, but with the calculated quantities shown as functions of $t_2$, with $t_1=t_3=0$. All other parameters are identical to those used in Fig.~\ref{fig1}. }\label{fig2}
\end{figure}

A similar investigation as a function of $t_{2}$ is shown in Fig. \ref{fig2} with $t_{1} = t_{3}= 0$. In this case $\textrm{B(E2};2_{2}^{+}\rightarrow 0_{1}^{+})$ reaches the minimum value $B(E2)=6.4 \times 10^{-6}$~W.u. at $t_{2}=-144.5$~keV.  In contrast to the sharp, well-defined minimum shown in Fig. \ref{fig1} (a), the minimum in Fig. \ref{fig2}(a) is broad and smooth. Here, the corresponding quadrupole moments (values corresponding to the dashed lines) in Fig. \ref{fig2}(b) are also inconsistent with the experiment results, where both calculated values of $Q(4_{1}^{+})$ and $Q(6_{1}^{+})$ are nearly zero. 

Thus, either the $[ L \times  Q \times  L]^{(0)}$ term or $[( L \times  Q )^{(1)} \times ( L  \times  Q )^{(1)}]^{(0)}$ term can suppress $B(E2; 2_{2}^{+}\rightarrow 0_{1}^{+})$ to a value compatible with experiment. However, neither parameter variation along reproduces the observed quadrupole moments. It is also worth noting that minimizing $B(E2;2_2^+\rightarrow0_1^+)$ with respect to $t_2$ requires $|t_2|=144.5$~keV. Such a large value would induce sizable shifts in the calculated energy levels. So the subsequent analysis will focus the on the region near $t_1=16.5$~keV. 
\begin{table}
 \renewcommand\arraystretch{1.3}
\caption{
Absolute $B(E2)$ values (in W.u.) for the $2_2^+\rightarrow0_1^+$ transitions and quadrupole moments (in eb) of the $2_1^+$ and $2_2^+$ states
in $^{196}$Pt. Experiment values are taken from Ref.~\cite{long2007}. The triaxial-rotor results obtained with $\gamma=30^\circ$ are
shown for comparison \cite{wood2004}. The parameters used in the present calculation (SU3-IBM) are $\alpha=362.5$keV, $a_{1}=589.4$keV, $a_{2}=277.0$keV, $a_{3}=103.1$keV, $t_{1}=17.56$ keV, $t_{2}=-4.95$ keV, $t_{3}=0$. The effective charge used in the calculation is $e=2.44~(\mathrm{W.u.})^{1/2}$.}
\centering
\begin{tabular}{cccc}
\hline
\textrm{Quantity} &
\textrm{Experiment} &
\textrm{Triaxial}  &
\textrm{SU3-IBM} \\
\hline
$B(E2;2_{2}^{+}\rightarrow 0_{1}^{+})$ & $<7.8\times10^{-6}$ & 0& $5.5\times 10^{-6}$ \\
$Q(2_{1}^{+})$ & 0.62  & 0 & 0.018\\
$Q(2_{2}^{+})$& -0.39 & 0 & $8.54\times 10^{-7}$\\
\hline    
\end{tabular}
\label{tab:table2}
\end{table}

While the scans shown in Figs. \ref{fig1} and \ref{fig2} reveal the overall parameter dependence, the extent of the improvement will become clearly through a direct comparison of the calculated observables with experimental data and previous theoretical results. In Table~\ref{tab:table2} selected $B(E2)$ values and spectroscopic quadrupole moments obtained in the present calculation are compared with experimental and other theoretical results. As shown in Table~\ref{tab:table2}, the inclusion of $H_{D}$ reduces the previously calculated value of $B(E2; 2_{2}^{+}\rightarrow 0_{1}^{+})$ from 3.95 W.u. \cite{zhou2027} to $5.5\times 10^{-6}$ W.u., which is consistent with the experimental measurement. Nevertheless, the calculated $Q(2_1^+)$ and $Q(2_2^+)$
are very small and differ significantly from the experimental data. However, our calculation are similar to those obtained by triaxial model at $\gamma=30^{\circ}$, where the vanishing transition was attributed to the destructive interference \cite{wood2004}. Because the effective triaxiality in the present calculation is $\gamma=32^\circ$, a value close to that adopted in the triaxial-rotor calculation, these similarities indicate that the destructive interference has been reproduced in our model. 

\section{The results and comparison}

The parameter scans in Figs.~\ref{fig1} and \ref{fig2} show that the values minimizing $B(E2;2_{2}^{+}\rightarrow0_{1}^{+})$ lead to significant discrepancies in the quadrupole moments. To obtain a more balanced description of these observables, we therefore relax the constraint on the value of $B(E2;2_{2}^{+}\rightarrow0_{1}^{+})$. Instead, we consider a parameter set that improves the description of the quadrupole moments while retaining a reduced $2_2^+\rightarrow0_1^+$ transition strength. A representative choice is given by $t_1=3.8$~keV, $t_2=0.68$~keV, and $t_3=15$~keV.

The quadrupole moments obtained with this parameter set are compared with the experimental data and the previous results in Table~\ref{table3}. The present calculation corrects the sign of $Q(6_1^+)$, yielding $-$0.17 eb, which is in close agreement with the corresponding experimental value of $-$0.18 eb. It also retains the correct signs of $Q(2_1^+)$, $Q(2_2^+)$, and $Q(4_1^+)$. However, the quantitative agreement is mixed. The $Q(2_2^+)$ value shows better agreement with experimental data than that reported in the previous calculation, while $Q(2_1^+)$ and $Q(4_1^+)$ are further underestimated. The largest remaining discrepancy occurs for $Q(4_1^+)$, where the present result is only 0.23 eb, compared with the experimental value 1.03 eb. Thus the present parameter set reproduces the signs of all four quadrupole moments and resolves the incorrect sign of $Q(6_1^+)$, but it does not uniformly improve their magnitudes.

\begin{table}
 \renewcommand\arraystretch{1.2}
\caption{The experimental and theoretical quadrupole moments (in eb) for some low-lying states in $^{196}$Pt. 
Experimental and previous values are taken from Ref. \cite{long2007} and Ref. \cite{zhou2027}, respectively. 
The results of this work are obtained with $t_{1}=3.8$keV, $t_{2}=0.68$keV, $t_{3}=15.0$keV. Other parameters are: $\alpha=362.5$keV, $a_{1}=589.4$keV, $a_{2}=277.0$keV, $a_{3}=103.1$keV. The corresponding effective charge of calculations values is $e$=2.57 (W.u)$^{1/2}$ .}
\centering
\begin{tabular}{c c c c}
\hline
\textrm{$Q(L_{i})$}&
\textrm{Experiment}&
\textrm{Previous}&
\textrm{Present}\\
\hline
$Q(2_{1}^{+})$ & +0.62 & +0.57 & +0.46  \\

$Q(2_{2}^{+})$ & -0.39 & -0.64 & -0.52  \\

$Q(4_{1}^{+})$ & +1.03 & +0.48 & +0.23 \\

$Q(6_{1}^{+})$ & -0.18 & 0.18 & -0.17 \\
\hline
\end{tabular}
\label{table3}
\end{table}

The corresponding B(E2) values are compared with experimental and the previous results in Table~\ref{tab:table3}. For the present parameter set, $B(E2; 2_{2}^{+}\rightarrow 0_{1}^{+})$ reduced from previous value of 3.95 W.u. to 2.66 W.u. Although this value represents a reduction relative to the previous calculation, the result remains far above the experimental upper limit of
$7.8\times10^{-6}$~W.u. The strong suppression obtained in the preceding section is therefore no longer maintained when the parameters are adjusted to improve the quadrupole moments. It can be seen that most of the calculated $B(E2)$ values remain close to their previous results. However, several transitions with small previous values undergo large relative changes, particularly $B(E2;4_{2}^{+}\rightarrow2_{1}^{+})$,
$B(E2;6_{2}^{+}\rightarrow4_{1}^{+})$, and
$B(E2;2_{3}^{+}\rightarrow4_{1}^{+})$. These variations do not uniformly improve the agreement with experiment. For example,
$B(E2;6_{2}^{+}\rightarrow4_{1}^{+})$ decreases from $0.49$ to $0.01$~W.u.,
whereas the experimental value is $0.48(14)$~W.u. Meanwhile,
$B(E2;2_{3}^{+}\rightarrow4_{1}^{+})$ increases from $0.24$ to $1.01$~W.u., compared with the experimental value $0.13(12)$~W.u.

\begin{table}
 \renewcommand\arraystretch{1.2}
\caption{%
Absolute $B(E2)$ values (in W.u.) for $E2$ transitions between the low-lying normal states in $^{196}$Pt. Experimental and previous values are taken from Ref. \cite{long2007} and Ref. \cite{zhou2027}, respectively. The parameters of theoretical calculations (Present) are the same as those used in Table 2. 
}
\centering
\begin{tabular}{ccccc}
\hline
\textrm{$L_{i}$}&
\textrm{$L_{f}$}&
\textrm{Experiment}&
\textrm{Previous}&
\textrm{Present}
\\
\hline
$2_{1}^{+}$ & $0_{1}^{+}$ & 40.60(20) & 40.6 & 40.6 \\

$2_{2}^{+}$ & $2_{1}^{+}$ & 54(+11 -12)& 53.0 & 54.7 \\
    \quad & $0_{1}^{+}$ & $<7.8\times 10^{-6}$ & 3.95 & 2.66  \\ 
    
$4_{1}^{+}$ & $2_{1}^{+}$ & 60.0(9) & 51.9 & 52.5 \\

$0_{2}^{+}$ & $2_{1}^{+}$ & 2.8(15) & 0.03 & 0.09 \\
\quad & $2_{2}^{+}$ & 18(10) & 58.3 & 55.9 \\

$6_{1}^{+}$ & $4_{1}^{+}$ &73(+4 -73) & 47.1 & 50.4 \\

$4_{2}^{+}$ & $4_{1}^{+}$ & 17(6) & 27.8 & 29.1 \\
\quad & $2_{1}^{+}$ & 0.56(+12 -17) & 1.06 & 0.22 \\
\quad & $2_{2}^{+}$ & 29(+6 -29) & 26.03 & 29.7\\

$2_{3}^{+}$ & $4_{1}^{+}$ & 0.13(12) & 0.24 & 1.01 \\
\quad & $2_{2}^{+}$ & 0.26(23) & 2.71 & 2.45 \\
\quad & $0_{1}^{+}$ & 0.0025(24) & 0.030 & 0.023 \\
\quad & $0_{2}^{+}$ & 5(5) & 34.3 & 35.1 \\

$0_{3}^{+}$ & $2_{1}^{+}$ & $<5.0$ & 8.26 & 8.54 \\
\quad & $2_{2}^{+}$ & $<0.41$ & 2.07 & 1.76 \\

$6_{2}^{+}$ & $6_{1}^{+}$ & 16(5) & 14.5 & 15.4 \\
\quad & $4_{1}^{+}$ & 0.48(14) & 0.49 & 0.01 \\
\quad & $4_{2}^{+}$ & 49(13) & 24.7 & 27.2 \\

$8_{1}^{+}$ & $6_{1}^{+}$ & 78(+10 -78) & 31.6 & 38.4  \\

\hline
\end{tabular}
\label{tab:table3}
\end{table}

\begin{figure}
\includegraphics[width=1.0\columnwidth]{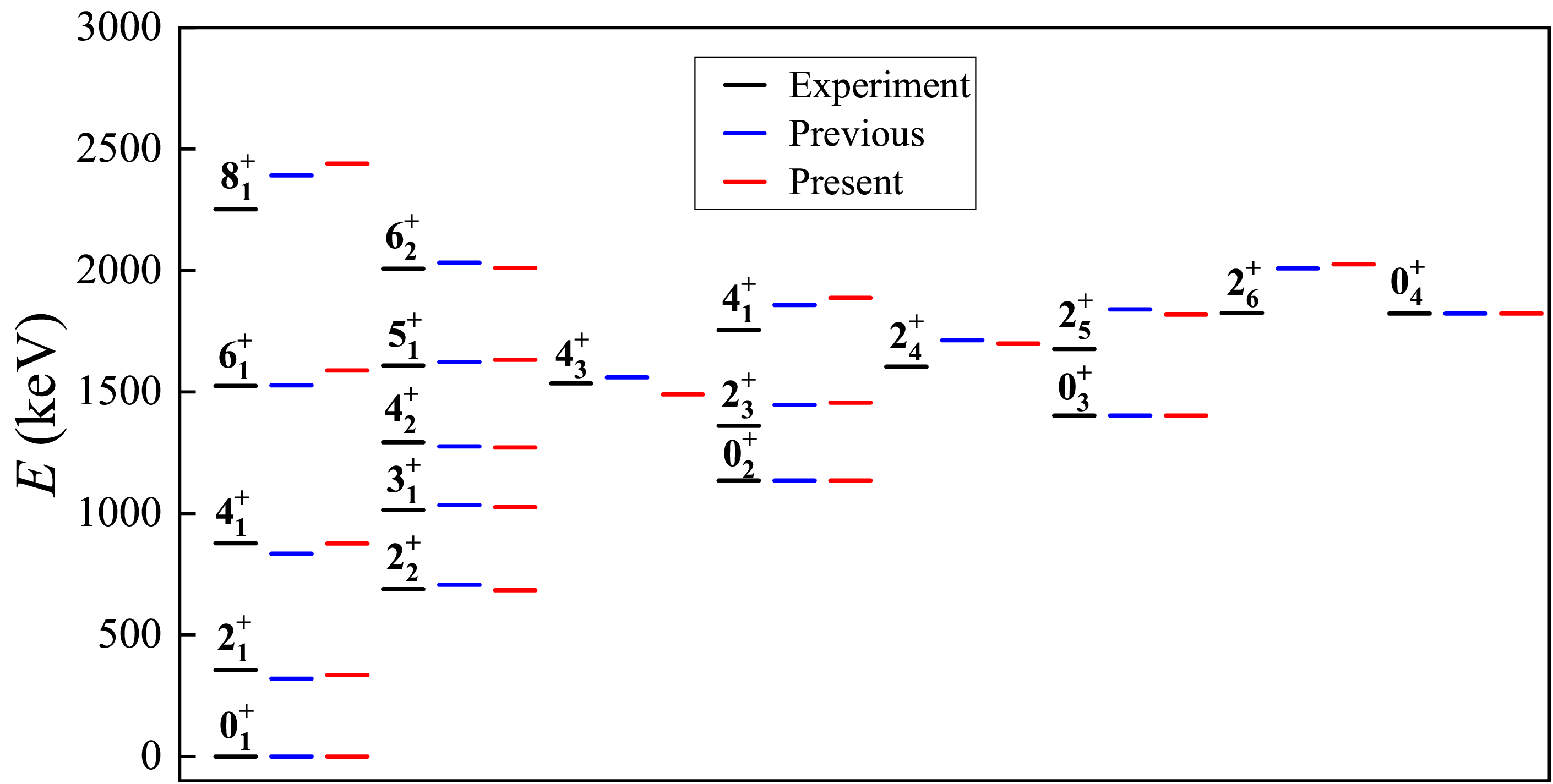}
\caption{\label{fig:epsart} Experimental and calculated energy levels of $^{196}$Pt. The experimental data (black lines) are taken from \cite{long2007}. The previous calculation (blue lines) uses  $t_{1}=0$, $t_{2}=0$, $t_{3}=13.0$ keV. The present calculation (the red line) uses  $t_{1}=3.8$ keV, $t_{2}=0.68$ keV, $t_{3}=15.0$ keV. Other parameters, which are common to both calculations, are fixed at $\alpha=362.5$ keV, $a_{1}=589.4$ keV, $a_{2}=277.0$ keV, and $a_{3}= 103.1$ keV.}\label{fig3}
\end{figure}

After examining the electromagnetic properties, we now turn to discussion of energy levels. The comparison between the experimental and calculated energy levels is shown in Fig. \ref{fig3}. It can be seen that the energies of the $0^{+}$ state are identical to those in the previous calculation, because the parameters of $n_{d}$ and $H_{S}$ are the same in the two calculations, and $H_{D}$ contributes only to excited states. For the non-$0^{+}$ states, the levels in the ground band shift slightly upward, whereas the $4_3^+$ state moves downward. Most of the other levels remain close to our previous values. The energy spectrum is therefore less sensitive to the additional rotational terms than the electromagnetic observables discussed above in this parameter set. 

\section{Discussion}

\begin{figure}
\centering
\includegraphics[width=0.6\columnwidth]{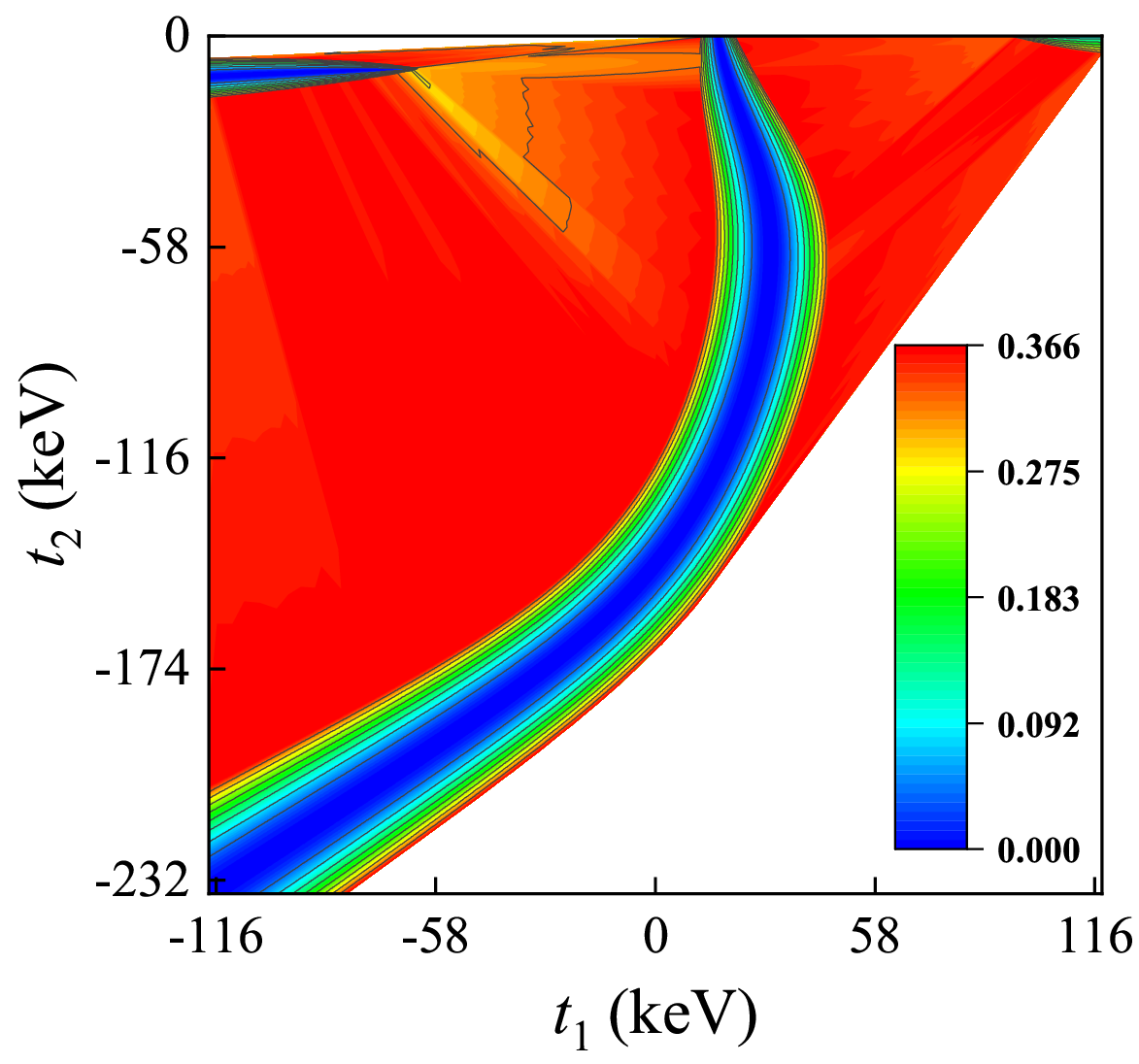}
\caption{Calculated $B(E2;2_2^+\rightarrow0_1^+)$ (unit in W.u.) as functions of
$t_1$ and $t_2$. Other parameters are $\alpha=362.5$ keV, $a_{1}=589.4$ keV, $a_{2}=277.0$ keV, $a_{3}= 103.1$ keV, and $t_{3}=0$. }
\label{fig4}
\end{figure}

\begin{figure}
\centering
\includegraphics[width=0.6\columnwidth]{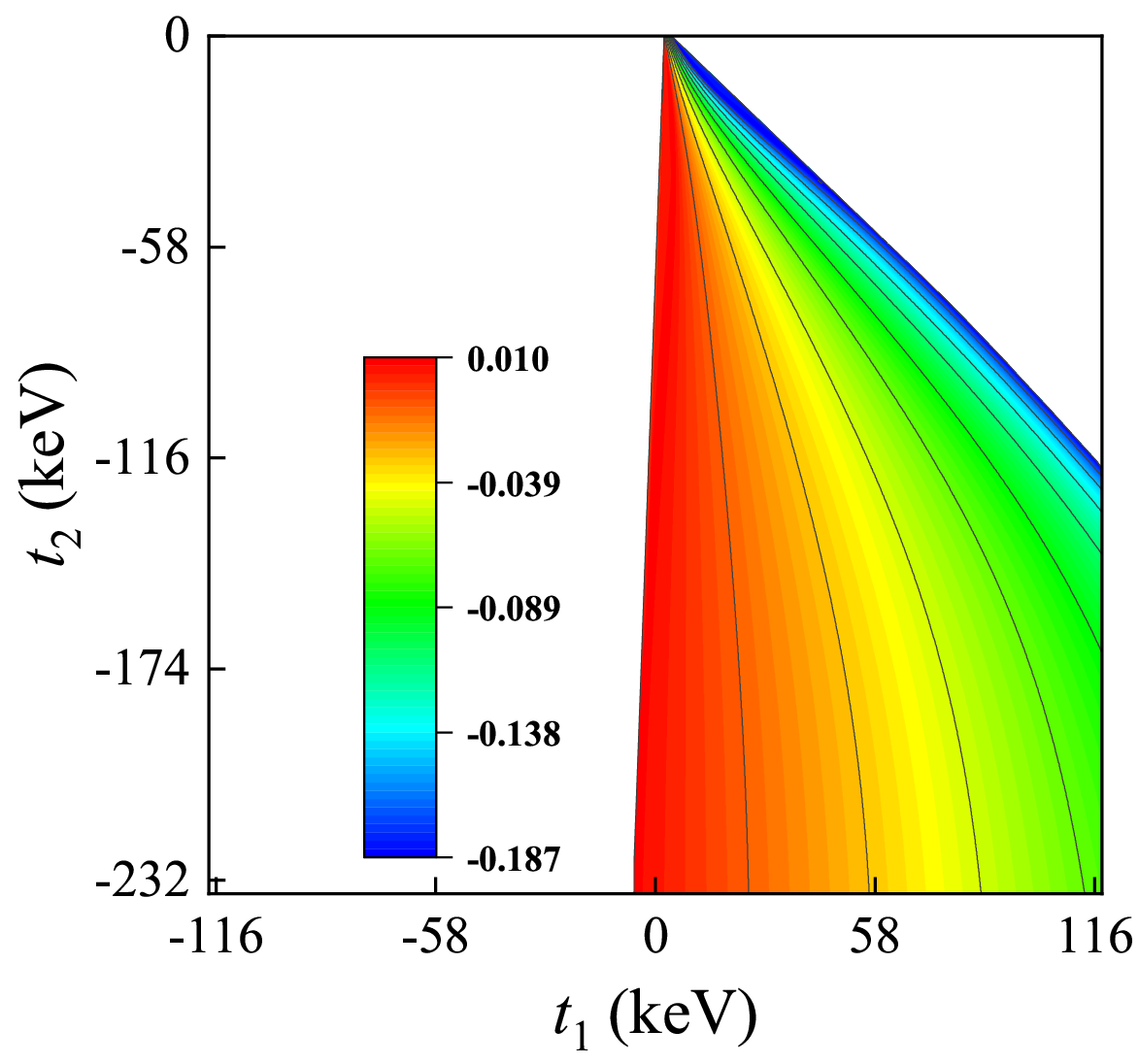}
\caption{Calculated $Q(6_1^+)$ (unit in eb)as functions of
$t_1$ and $t_2$. Other parameters are $\alpha=362.5$ keV, $a_{1}=589.4$ keV, $a_{2}=277.0$ keV, $a_{3}= 103.1$ keV, and $t_{3}=0$. }
\label{fig5}
\end{figure}

Figs.~\ref{fig4} and \ref{fig5} show the parameter regions (the dark blue region) in the $(t_1,t_2)$ plane that are compatible with the experimental 
$B(E2;2_{2}^{+}\rightarrow0_{1}^{+})$ value and the $Q(6_{1}^{+})$ value, respectively. As shown in Fig.~\ref{fig4}, a relatively broad region yields a strongly suppressed $B(E2;2_{2}^{+}\rightarrow0_{1}^{+})$ value. In contrast, the region yielding
a negative $Q(6_1^+)$ near $-$0.18 eb is much more narrow, as illustrated in
Fig.~\ref{fig5}. The overlap between these two regions is therefore small. When the constraints from additional measured quadrupole moments are included, the compatible region
is further narrowed and shifts away from the region  of the nearly zero $B(E2;2_{2}^{+}\rightarrow0_{1}^{+})$ value.
This  explains why the present parameter set, although successful in correcting the sign of $Q(6_{1}^{+})$, still gives $B(E2;2_{2}^{+}\rightarrow0_{1}^{+})=2.66$~W.u., well above the experimental result. 

The triaxial-rotor calculations of Wood \textit{et al.} provide a useful indication of how this limitation might be overcome \cite{wood2004, allmond2010}. 
In their calculations, the destructive interference can be found for both $\gamma=30^\circ$ and $\gamma=20.5^\circ$, resulting in strong suppression of the $B(E2;2_2^+\rightarrow0_1^+)$. The essential difference between these two cases lies in the quadrupole moments. For $\gamma=30^\circ$, the destructive interference is accompanied by the vanishing of $Q(2_1^+)$ and $Q(2_2^+)$ values. A similar pattern is also obtained in the present calculation at $\gamma_{\mathrm{eff}}=32^\circ$. However, for $\gamma=20.5^\circ$, the destructive interference mechanism persistse, while finite quadrupole moments of $Q(2_1^+)=0.50$ and $Q(2_2^+)=-0.50$~eb are obtained. Although Wood \textit{et al.} did not report $Q(4_1^+)$ and $Q(6_1^+)$, their results suggest that an appropriate $\gamma$ deformation may reconcile these two aspects of the $E2$ data.

Realizing an effective triaxiality of $\gamma = 20.5^\circ$ within the present SU(3)-based model is not straightforward. The parameters $a_1$, $a_2$, and $a_3$ select in this paper correspond to $(\lambda,\mu)=(4,4)$, which in turn corresponds to $\gamma=30^\circ$ in the SU(3) symmetry limit. The $n_d$ term breaks the SU(3) symmetry and induces mixing among different SU(3) irreps, shifting the effective triaxiality from the
strict SU(3) value to $\gamma_{\mathrm{eff}}=32^\circ$. Although further
adjustment of the $n_d$ term can enhance
this mixing, our previous studies suggest that it is unlikely to be sufficient to reach $20.5^\circ$.  An alternative approach is to vary $\chi$ slightly away from its SU(3)
value, which provides another approach of the SU(3) symmetry breaking and may modify the effective triaxiality. Future calculations will quantify this effect and examine whether 
$\gamma_{\mathrm{eff}}$ can be shifted to $20.5^\circ$ while preserving the destructive interference required for the suppressed transition and maintaining a
satisfactory overall description of $^{196}$Pt. Additional model extensions such as IBM-2 or configuration mixing may need to be explored if this approach proves insufficient.

\section{Conclusion}

Motivated by the destructive-interference effect identified in the geometric triaxial-rotor model, we have investigated $^{196}$Pt using an extended Hamiltonian that includes the SU(3) mapping terms of the rigid triaxial rotor. The study is aimed to address two discrepancies in our previous calculation: the overestimated $B(E2;2_2^+\rightarrow0_1^+)$ value and the incorrect positive sign of $Q(6_1^+)$. The transition strength can be strongly suppressed to near-zero values, but this suppression is accompanied by significant deviations in the calculated spectroscopic quadrupole moments.  When the strict near-zero condition on $B(E2;2_2^+\rightarrow0_1^+)$ is relaxed, a more balanced description of the low-lying states can be obtained. In particular, the present calculation reproduces the experimental signs of all four measured quadrupole moments, including the negative sign of $Q(6_1^+)$, while maintaining a generally satisfactory description of the other low-lying observables. Nevertheless, this compromise still leaves $B(E2;2_2^+\rightarrow0_1^+)$ above the experimental upper limit, and some quantitative discrepancies remain, most notably the underestimation of $Q(4_1^+)$. Thus, we will investigate $^{196}$Pt further in subsequent work.

\funding{This work is supported by  Scientific Research Fund of Hunan Provincial Education Department (Grant No. 24B0639).}

\roles{These authors contributed equally to this work. }


%
%

\end{document}